\ifdefined\pdfminorversion\pdfminorversion=7\relax\fi
\documentclass[sigconf,nonacm,balance=false]{acmart}
\usepackage{amsmath,booktabs}
\usepackage[ruled,vlined,linesnumbered]{algorithm2e}

\setcopyright{none}
\acmConference{}{}{}
\acmBooktitle{}
\acmDOI{}
\acmISBN{}
\theoremstyle{remark}
\newtheorem{example}{Example}
\DeclareTextFontCommand{\texttt}{\upshape\ttfamily}

\begin{document}
\setlength{\emergencystretch}{1.5em}
\title{A Composable Graph Index for Hybrid Vector Search}

\author{Tengyue Guo}
\email{2310724@stu.neu.edu.cn}
\orcid{0009-0004-5833-772X}
\affiliation{%
  \institution{Northeastern University}
  \city{Shenyang}
  \country{China}
}

\author{Bin Wang}
\email{binwang@mail.neu.edu.cn}
\authornote{Corresponding author.}
\affiliation{%
  \institution{Northeastern University}
  \city{Shenyang}
  \country{China}
}

\author{Ziwen Song}
\email{qingyunyimo@outlook.com}
\affiliation{%
  \institution{Northeastern University}
  \city{Shenyang}
  \country{China}
}

\author{Xiaochun Yang}
\email{yangxc@mail.neu.edu.cn}
\affiliation{%
  \institution{Northeastern University}
  \city{Shenyang}
  \country{China}
}

\begin{abstract}
Hybrid search combines approximate nearest neighbor search with predicates over structured attributes, such as category or price conditions. For graph-based methods, a graph built over the full dataset typically reflects vector proximity and may lack useful edges among objects satisfying a predicate. When only a small fraction of objects satisfy it, restricting traversal to them may break search paths, while traversing other objects adds overhead. Building separate graphs for the potentially exponential number of subsets would require prohibitive space. The challenge is to provide effective navigation for different predicates while controlling search and storage costs.

We present \textbf{iPreGraph}, a composable graph indexing framework for general Boolean predicates over multiple structured attributes. It organizes objects into attribute-based groups of different sizes and builds reusable base graphs for them. For each query, iPreGraph selects and combines edges from the base graphs to construct a \emph{predicate-dedicated graph} over the objects satisfying the predicate. Search proceeds on this graph, with its edges composed on demand during traversal. This composition allows iPreGraph to reuse pre-built edges from attribute groups relevant to the current predicate, select more suitable neighbors, and reduce exploration of objects that fail the predicate without constructing a separate index for each predicate. Experiments on five real-world vector datasets cover numeric, categorical, and hybrid predicates. At Recall@10~$\geq 0.90$, iPreGraph outperforms all evaluated baselines on most workloads, delivering up to $41.7\times$ the throughput of the fastest baseline on the same workload.
\end{abstract}

\maketitle
\hypersetup{pdfauthor={Tengyue Guo, Bin Wang, Ziwen Song, Xiaochun Yang},pdfsubject={Hybrid vector search and graph indexing}}
\pagestyle{plain}
\thispagestyle{plain}


\section{Introduction}

\begin{figure}[htbp]
    \centering
    \includegraphics[width=\linewidth]{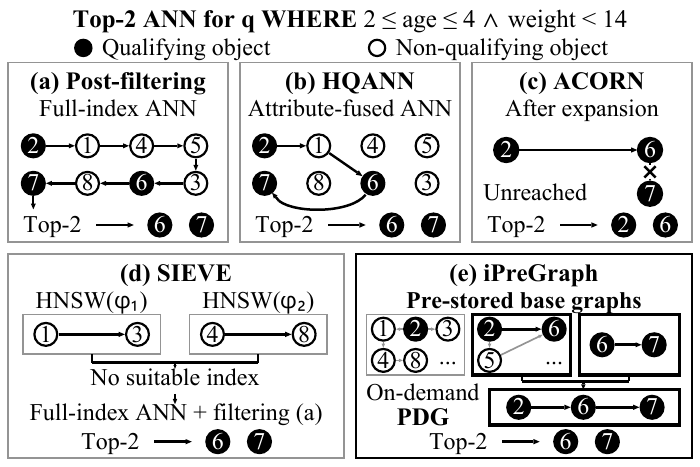}
    \Description{Five search strategies process the same age and weight constraints. Objects 6 and 7 are the two target neighbors. The last panel shows a graph composed from precomputed base graphs.}
    \caption{Illustration of hybrid search for the same query (target results: objects~6 and~7).}
    \label{intro}
\end{figure}

Approximate nearest neighbor search (ANNS)~\cite{8594636,10.1145/3709693,10.1007/s00778-024-00864-x,10.5555/2969033.2969086,2007Multi,10.14778/2856318.2856324,6619223,5432202,6909695,7410582,10.14778/3424573.3424580,10.5555/313559.313768,10.14778/3303753.3303754,7780985,163414,2000Navigation,2014Approximate} is a core component of high-dimensional retrieval, supporting applications such as question answering~\cite{karpukhin-etal-2020-dense,shi-etal-2023-qadynamics,luo-etal-2024-chatkbqa} and retrieval-augmented generation (RAG)~\cite{Balaguer2024RAGVF,pmlr-v162-borgeaud22a,Wang2024UniMSRAGAU}. In practice, retrieval results must often satisfy SQL-like predicates over multiple structured attributes. For example, a user may search for pets visually similar to a reference image subject to $(2\leq\texttt{age}\leq4)\land(\texttt{weight}<14)$, with age measured in years and weight in kilograms, as illustrated in Figure~\ref{intro}. This combination of ANNS and attribute predicates is known as \emph{hybrid search}. Objects satisfying the predicate are referred to as \emph{qualifying objects}.\par

Traditional filtering methods implement hybrid search by separating predicate evaluation from vector search. Pre-filtering first identifies qualifying objects, but searching this subset can still incur substantial distance computation costs when it is large. Post-filtering searches a vector index and then removes non-qualifying results. When only a small fraction of objects satisfy the predicate, the search may examine many non-qualifying objects before obtaining enough valid results, since the predicate does not guide navigation. Figure~\ref{intro}(a) illustrates this overhead: the search visits non-qualifying objects~1, 4, 5, 3, and~8 before returning objects~6 and~7. These limitations motivate providing effective navigation directly among qualifying objects, so that search can focus on promising candidates without exhaustively scanning the qualifying subset or exploring many irrelevant objects.\par

An ideal index for an individual query would provide neighborhood connections tailored to its qualifying subset. However, storing a dedicated graph for every possible subset is impractical: general Boolean predicates can induce exponentially many distinct subsets, and separate indexes would duplicate substantial neighborhood information. The central challenge is therefore to provide effective navigation for changing qualifying subsets without incurring prohibitive index space or query-time exploration costs.\par

Existing graph-based methods address this challenge in different ways. HQANN~\cite{10.1145/3511808.3557610} incorporates attributes into distance evaluation (Figure~\ref{intro}(b)), but suitable encodings become difficult to design for heterogeneous attributes and complex predicates. ACORN~\cite{10.1145/3654923} expands neighborhoods to improve reachability, while NaviX~\cite{10.14778/3749646.3749704} adapts exploration according to the fraction of qualifying neighbors. Both explore predicate-agnostic graphs, where sparse qualifying objects can remain difficult to reach. In Figure~\ref{intro}(c), object~7 remains unreached after ACORN's expansion. SIEVE~\cite{10.14778/3749646.3749725} builds HNSW sub-indexes from historical workloads. When no suitable sub-index is available, its cost model selects full-index search or brute-force search. Figure~\ref{intro}(d) shows the full-index case with predicate filtering. To improve search when few objects qualify, Curator~\cite{10.1145/3786635} complements graph search with a shared clustering tree containing label-specific indexes. For a complex predicate without a prebuilt or cached index, Curator constructs a temporary index from sorted qualifying IDs following the tree's partitioning. Obtaining these IDs may require scanning attributes when no suitable attribute index is available.\par

We address this problem with \textbf{iPreGraph}, a composable graph indexing framework for general Boolean predicates over multiple structured attributes. Inspired by iRangeGraph's on-demand composition of range-dedicated graphs~\cite{10.1145/3698814}, iPreGraph organizes a hierarchy of reusable \emph{base graphs}. Each base graph is a pre-built proximity graph over an attribute-based group of objects, with edges determined by vector distances. For any given query predicate, iPreGraph selects edges from relevant base graphs to compose a \emph{predicate-dedicated graph} (PDG) for ANN search. Composition proceeds as objects are expanded during ANN search, allowing different qualifying subsets to reuse the shared index without constructing a complete graph before each search. Figure~\ref{intro}(e) illustrates this idea: selecting edges $2\rightarrow6$ and $6\rightarrow7$ from two base graphs enables navigation among qualifying objects~2, 6, and~7.\par

Realizing this framework requires addressing three technical challenges: (1) choosing which object subsets to index before query predicates are known, while balancing useful connections against construction and storage costs; (2) selecting effective connections from the base graphs when directly retained edges provide insufficient navigation, without excessive exploration; and (3) locating relevant base graphs at suitable scales without inspecting the entire index or performing expensive predicate decomposition. We address these challenges through the following designs.\par

\noindent\textbf{Reusable base graphs over hierarchical attribute groups.}
iPreGraph orders objects by their attributes and constructs a base graph for each segment in a hierarchy. Each object therefore has neighbors selected within attribute-based groups of different sizes. A qualifying neighbor missing from a global graph may become available in a base graph constructed over fewer objects. Queries reuse edges from these groups according to their predicates. For $n$ objects and a maximum out-degree of $M$, the hierarchy contains $O(n)$ base graphs with total graph storage of $O(nM\log n)$, avoiding separate indexes for all predicate-induced subsets (Section~\ref{sec:index-structure}).\par

\noindent\textbf{Coordinated, on-demand edge selection.}
iPreGraph develops an edge selection strategy that coordinates navigation between separated qualifying regions with local refinement within them. The strategy discovers qualifying neighbors through direct edges and short paths containing non-qualifying intermediate objects. These paths expose candidate edges that may be absent from the predicate-induced subgraphs of the base graphs. A separate candidate budget is reserved for local neighbors, allowing a unified ANN search to explore different qualifying regions while refining promising candidates within each region. Exploration depth and candidate budgets control selection overhead, and edges are selected only when an object is expanded during ANN search (Section~\ref{sec:pdg-search}).\par

\noindent\textbf{Efficient graph retrieval and scale selection.}
iPreGraph uses hierarchical traversal and conservative attribute summaries to identify potentially relevant base graphs. Summary-guided graph selection prunes irrelevant segments and skips unnecessary layers without explicitly decomposing the predicate region. To provide more local neighbors when qualifying objects are fragmented, range merging enlarges local search domains while limiting the number of included non-qualifying objects. When exact decomposition is expensive, conservative covers can provide enlarged search domains directly. These techniques reduce graph selection and range-processing overhead while broadening local exploration. Predicate verification ensures that returned objects satisfy the original predicate (Section~\ref{sec:pdg-optimization}).\par

The remainder of this paper is organized as follows. Section~2 presents the preliminaries. Sections~3 and~4 describe iPreGraph and its optimizations. Section~5 reports the experimental results. Section~6 reviews related work, and Section~7 concludes the paper.\par

\section{Preliminaries}

This section reviews iRangeGraph and then defines hybrid search with general predicates over multiple structured attributes.

\subsection{Background}

iRangeGraph~\cite{10.1145/3698814} is a graph-based method for approximate nearest neighbor search under numeric range constraints. In its basic single-attribute setting, it sorts objects by their numeric attribute values and organizes the sequence into a segment tree~\cite{deberg2008computational}. Each node stores an \emph{elemental graph}: an approximate relative neighborhood graph (RNG)~\cite{TOUSSAINT1980261} constructed using vector distances over the objects in that segment. These graphs provide neighborhood connections at different attribute-range scales.\par

At query time, qualifying objects form a contiguous range in the sorted sequence. iRangeGraph selects edges from the elemental graphs on demand to form a \emph{range-dedicated graph} for ANN search. For each expanded object, edge selection follows its root-to-leaf path, prioritizing higher-layer edges and retaining neighbors within the query range. A layer is skipped when the current segment and its child containing the object cover the same qualifying objects. Selection stops when the candidate budget is reached or after processing a segment fully contained in the query range. Algorithm~\ref{alg:IntraRange} summarizes this strategy using our candidate-budget and visited-flag notation. In the algorithm, $n$ denotes the number of objects, and object identifiers and range endpoints refer to positions in the sorted sequence.\par

\begin{algorithm}
  \caption{Edge Selection in iRangeGraph}
  \small
  \label{alg:IntraRange}
  \KwIn{$o$: current object; $count$: candidate budget; $[L,R]$: query range; $\mathcal{N}=\{\mathcal{N}_{lay,v}\}$: neighbors of $v$ at layer $lay$; $\mathit{visited}[]$: visited flags.}
  \KwOut{$\mathcal{U}$: at most $count$ neighbor candidates.}
  $\mathcal{U}\gets\emptyset$; $lay\gets0$; $[l,r]\gets[1,n]$\;
  \While{$l<r$ \textbf{and} $|\mathcal{U}|<count$}{
    $[l_c,r_c]\gets$ the child range of $[l,r]$ containing $o$\;
    \If{$[l_c,r_c]\cap[L,R]\neq[l,r]\cap[L,R]$}{
      \ForEach{$u\in\mathcal{N}_{lay,o}$ such that $L\leq u\leq R$ and $\neg\mathit{visited}[u]$}{
        $\mathcal{U}\gets\mathcal{U}\cup\{u\}$\;
        \If{$|\mathcal{U}|\geq count$}{
          \Return $\mathcal{U}$\;
        }
      }
    }
    \If{$[l,r]\subseteq[L,R]$}{
      \Return $\mathcal{U}$\;
    }
    $(l,r,lay)\gets(l_c,r_c,lay+1)$\;
  }
  \Return $\mathcal{U}$\;
\end{algorithm}

iRangeGraph also supports conjunctive range constraints over multiple numeric attributes. Its extension constructs the index using one attribute and selects a range-dedicated graph according to that attribute's query range. Constraints on the remaining attributes are handled through in-filtering, post-filtering, or a probabilistic combination of the two. When only a small fraction of objects within the selected range satisfy the complete predicate, many neighbors in the selected graph may not qualify. Excluding these neighbors can interrupt paths to closer qualifying objects, whereas retaining them increases traversal and distance computation costs. To provide more suitable connections among objects satisfying the complete predicate, iPreGraph adapts both index organization and edge selection: it groups objects using multiple numeric and categorical attributes to construct reusable base graphs, and uses the complete predicate at query time to select qualifying neighbors through direct edges and short paths in these graphs, composing the PDG on demand.\par

\subsection{Problem Definition}

Let $D=\{o_1,\ldots,o_n\}$ be a dataset, where each object $o_i=(\mathbf{x}_i,a_i)$ consists of a $d$-dimensional vector $\mathbf{x}_i$ and an $m$-dimensional attribute tuple $a_i=(a_i^{(1)},\ldots,a_i^{(m)})$. The attributes may be numeric or categorical, and $\delta(\cdot,\cdot)$ denotes the distance between two vectors.

\begin{definition}[Attribute Predicate]
\label{def:attribute-predicate}
An \emph{attribute predicate} $\varphi$ is a Boolean expression formed by combining atomic comparisons
$a^{(y)}\;\texttt{opr}\;c$ or
$a^{(y)}\;\texttt{opr}\;a^{(z)}$
using \texttt{AND}, \texttt{OR}, and \texttt{NOT}, where $y,z\in\{1,\ldots,m\}$, $c$ is a constant, and $\texttt{opr}\in\{=,\neq,<,\leq,>,\geq\}$ is defined for the operand types.
\end{definition}

A hybrid query is specified by $q=(\mathbf{x}_q,\varphi_q,k)$, where $\mathbf{x}_q$ is the query vector, $\varphi_q$ is an attribute predicate, and $k$ is a positive integer specifying the requested number of results.

\begin{definition}[Hybrid Search]
\label{def:hybrid-anns}
Given a dataset $D$ and a query $q=(\mathbf{x}_q,\varphi_q,k)$, let
$D_{\varphi_q}=\{o_i\in D\mid \varphi_q(a_i)=\texttt{true}\}$
be the qualifying set. The \emph{hybrid search} problem is to retrieve up to $k$ approximate nearest neighbors of $\mathbf{x}_q$ from $D_{\varphi_q}$ under the distance function $\delta$. Every returned object must satisfy $\varphi_q$; approximation applies only to nearest-neighbor retrieval.
\end{definition}

\section{Indexing and Search}
\label{sec:ipregraph}

This section presents iPreGraph's index organization and query processing. We first describe how attributes organize objects into reusable base graphs, then explain how edges from these graphs are selected on demand to compose a PDG during ANN search.\par

\subsection{Index Structure}
\label{sec:index-structure}

Challenge~1 is to choose which object subsets should have their own base graphs so that the index provides useful edges for diverse predicates with manageable storage. A single global graph may contain too few useful edges among the objects satisfying a particular predicate, whereas maintaining a separate graph for every possible qualifying subset can require exponential space. We therefore seek a shared collection of base graphs whose edges can be reused across queries.\par

Since predicates select objects through attribute conditions, a natural approach is to organize objects into hierarchical attribute-based groups and construct a graph for each group. Spatial hierarchies, such as R-trees~\cite{10.1145/602259.602266}, quadtrees~\cite{1974Quad}, and KD-trees~\cite{10.1145/361002.361007}, provide such groups at different scales. However, R-tree bounding rectangles may overlap, potentially requiring multiple intersecting regions to be examined. Quadtrees and their higher-dimensional extensions use multiway subdivision, offering fewer intermediate grouping scales than binary partitioning. KD-trees can also be binary and balanced, but each split in a standard KD-tree uses a single attribute, with different attributes incorporated through successive levels. We instead use multiple attributes jointly to determine an object ordering, then organize the resulting positions into a binary hierarchy. This separates attribute-specific ordering from hierarchical grouping and gives graph selection and composition a common position-range representation across numeric, categorical, and hybrid data.\par

Specifically, we map each attribute tuple $a_i$ to a scalar key $\pi(a_i)$ and sort objects by these keys, breaking ties deterministically. For numeric data, one option is to generate the key using a space-filling curve, such as Z-order~\cite{1966A}. For categorical data, objects can be ordered by label, where a label represents either a single categorical value or an encoded joint assignment of multiple categorical attributes. For hybrid data, numeric and label orderings can be combined: objects may first be grouped by label and then ordered by the numeric key within each group, or the numeric key may serve as the primary key with labels as the secondary key. Let $p_i\in\{1,\ldots,n\}$ denote the position of object $o_i$ in the resulting sequence.\par

We organize this sequence into a binary segment tree over $[1,n]$. Each internal node divides its range into two contiguous subranges of approximately equal size, and each leaf corresponds to one object. Each node stores an approximate RNG over its objects as a base graph. The use of segment trees and approximate RNGs follows iRangeGraph~\cite{10.1145/3698814}. Base graphs are constructed using vector distance $\delta$, with each object's out-degree bounded by $M$. Thus, attributes determine which objects share a base graph, while vector distances determine its edges. The hierarchy contains $O(n)$ base graphs, and each object belongs to $O(\log n)$ segments, giving total graph storage of $O(nM\log n)$. Any contiguous position range can also be represented by $O(\log n)$ tree nodes.\par

Within this hierarchy, binary partitioning approximately halves the number of covered objects at each level. Compared with larger fanouts, it retains more intermediate grouping scales for edge selection. These additional scales are useful for multi-attribute predicates, whose qualifying objects may occupy multiple disjoint position ranges: they provide more choices of base graphs for selecting edges between ranges and local neighbors within each range. Section~\ref{sec:exp5} evaluates this choice by varying the fanout and comparing against a quadtree-based adaptation of iRangeGraph. The binary hierarchy achieves higher throughput on the evaluated workloads.\par

A query predicate $\varphi_q$ defines a query region consisting of the attribute tuples satisfying the predicate. The positions of indexed objects in this region form a range set $\mathcal{I}_q=\Psi(\varphi_q)=\{I_1,\ldots,I_t\}$, where the ranges are maximal, contiguous, mutually disjoint, and sorted by their left endpoints, satisfying
\[
\bigcup_{j=1}^{t} I_j
=
\{p_i\mid o_i\in D_{\varphi_q}\}.
\]
Each range contains only qualifying objects, and consecutive ranges are separated by non-qualifying objects. Hybrid search can therefore be expressed as multi-range filtering ANN search over the sorted sequence. This representation applies to the attribute predicates defined earlier, including Boolean combinations, negation, and cross-attribute comparisons, allowing them to share the same graph composition and search mechanisms.\par

The usefulness of a base graph depends not only on how many objects satisfy the predicate but also on how these objects are distributed in the sequence. To characterize this distribution, we distinguish global and local selectivity. The global selectivity is $s=|D_{\varphi_q}|/n$, the fraction of qualifying objects in the dataset, which is independent of the ordering. For $D_{\varphi_q}\neq\emptyset$, we define the \emph{minimum covering range} as $I_{\min}=[L,R]$, where $L=\min_{o_i\in D_{\varphi_q}}p_i$ and $R=\max_{o_i\in D_{\varphi_q}}p_i$. It covers the entire range set $\mathcal{I}_q$, including non-qualifying objects in the intervening gaps. Its \emph{local selectivity} is
\begin{equation}
s_{\min}=\frac{|D_{\varphi_q}|}{R-L+1},
\label{eq:local-selectivity}
\end{equation}
where $R-L+1$ is the number of objects in the covering range. Since $|D_{\varphi_q}|\leq R-L+1\leq n$, we have $s\leq s_{\min}\leq1$. A larger $s_{\min}$ means a smaller proportion of non-qualifying objects within $I_{\min}$. Even when global selectivity is low, concentrating qualifying objects can make base graphs with a higher qualifying-object density available for edge selection. We therefore aim to increase $s_{\min}$ through attribute-based ordering.\par

The hierarchy provides reusable edges at multiple scales, while $\mathcal{I}_q$ identifies the objects selected by each query. Section~\ref{sec:pdg-search} addresses Challenge~2 by selecting these edges on demand to support navigation within and between ranges.\par

\subsection{PDG Composition and Search}
\label{sec:pdg-search}

Given the exact range set $\mathcal{I}_q$, we compose a PDG on demand during ANN search. Its vertices are qualifying objects, and an object's outgoing edges are selected when it is expanded. Each PDG edge either comes directly from a base graph or represents a short path through non-qualifying intermediate objects, with both endpoints satisfying the predicate.\par

\subsubsection{Edge Selection Strategy}

iRangeGraph's edge selection strategy targets a single contiguous range. When a query region corresponds to multiple disjoint ranges, a straightforward extension searches each range independently and merges the local results. If each of the $t$ ranges contains at least $k$ objects, this approach retrieves $t\times k$ local candidates although only $k$ final results are needed, incurring additional search and merging costs. It also ignores cross-range edges available in the base graphs. We therefore coordinate cross-range and intra-range edge selection within a unified ANN search over the objects represented by $\mathcal{I}_q$. Cross-range selection considers the entire range set to support navigation between ranges, while intra-range selection reserves a separate neighbor budget for local exploration.\par

Algorithm~\ref{alg:CrossRange} extends iRangeGraph's top-down traversal and skip-layer strategy (Algorithm~\ref{alg:IntraRange}). Each call examines base graphs along the root-to-leaf path containing its current object and initializes local bounds $[L,R]$ to $I_{\min}=[I_1.l,I_t.r]$, where $I_j.l$ and $I_j.r$ denote the endpoints of $I_j$. Qualifying neighbors are retained as candidates. For a non-qualifying neighbor, DFS recursively restarts the same procedure from the root along that object's tree path when the remaining hop budget permits. With $hop=2$, candidates are reached through at most two base-graph edges, potentially from different layers; tree descent does not consume graph hops. Non-qualifying intermediate objects serve only to discover qualifying endpoints: their query-vector distances are not computed, and they do not enter the ANN search queue.\par

\begin{algorithm}
  \caption{Cross-Range Edge Selection (CrossRange)}
  \small
  \label{alg:CrossRange}
  \KwIn{$o$; $count$;
  $\mathcal{I}_q=\{I_1,\ldots,I_t\}$: sorted, disjoint position ranges;
  $\varphi_q$: query predicate;
  $\mathcal{N}$;
  $hop$: remaining hop budget.}
  \KwOut{$\mathcal{U}$: at most $count$ qualifying candidates.}

  \If{$hop\leq0$ \textbf{or} $count\leq0$
      \textbf{or} $\mathcal{I}_q=\emptyset$}{
    \label{JI:2}
    \Return $\emptyset$\;
    \label{JI:3}
  }

  $\mathcal{U}\gets\emptyset$;
  $lay\gets0$;
  $[l,r]\gets[1,n]$;
  $[L,R]\gets[I_1.l,I_t.r]$\;

  \While{$l<r$ \textbf{and} $|\mathcal{U}|<count$}{
    \label{JI:4}

    $[l_c,r_c]\gets$ the child range of $[l,r]$
    containing the position of $o$\;
    \label{JI:prune}

    \If{$[l_c,r_c]\cap[L,R]
        \neq[l,r]\cap[L,R]$}{
      \label{line:alg4-OPT}

      \ForEach{$u\in\mathcal{N}_{lay,o}$}{
        \label{JI:5}

        \If{$\varphi_q(a_u)=\texttt{true}$}{
          \label{JI:6}
          $\mathcal{U}\gets\mathcal{U}\cup\{u\}$\;
          \label{JI:7}
        }
        \ElseIf{$hop>1$}{
          \label{JI:8}
          $\mathcal{U}\gets\mathcal{U}\cup
          \texttt{CrossRange}(u,count-|\mathcal{U}|,
          \mathcal{I}_q,\varphi_q,\mathcal{N},hop-1)$\;
          \label{JI:9}
        }

        \If{$|\mathcal{U}|\geq count$}{
          \label{JI:10}
          \Return $\mathcal{U}$\;
          \label{JI:11}
        }
      }
    }

    $(l,r,lay)\gets(l_c,r_c,lay+1)$\;
  }

  \Return $\mathcal{U}$\;
\end{algorithm}

Using $I_{\min}$ alone can lead to unnecessary graph inspections because it includes non-qualifying gaps between ranges. A segment may intersect $I_{\min}$ without containing any qualifying objects. Likewise, a segment and its child may cover the same qualifying objects despite having different intersections with $I_{\min}$. We therefore refine layer selection using the exact range set $\mathcal{I}_q$. Let $[l,r]$ denote the current segment and $[l_c,r_c]$ its child containing the current object's sorted position. The following two rules avoid inspections that the covering-range test cannot eliminate.\par

\noindent\textbf{\textsc{Opt}~1: Early termination.}
If $[l,r]\cap\left(\bigcup_{I\in\mathcal{I}_q}I\right)=\emptyset$, neither the current segment nor its descendants contain qualifying objects. We terminate the current call and return the candidates collected so far; other DFS branches continue.\par

\noindent\textbf{\textsc{Opt}~2: Layer skipping.}
If the intersection is nonempty and $[l,r]\cap\left(\bigcup_{I\in\mathcal{I}_q}I\right)
=
[l_c,r_c]\cap\left(\bigcup_{I\in\mathcal{I}_q}I\right)$, the child covers all qualifying objects in the current segment. We skip the current layer's adjacency list and descend to the child, repeating this decision while the qualifying coverage remains unchanged.\par

\begin{algorithm}
  \caption{CrossRange: Optimized Layer Decisions}
  \small
  \label{alg:CrossRangeplus}

  \tcc{Initialize $(j_L,j_R)\gets(1,t)$ before the while-loop
  in each call. Insert the following steps after
  Line~\ref{JI:prune} of Algorithm~\ref{alg:CrossRange}.}

  \lWhile{$j_L\leq j_R$ \textbf{and} $I_{j_L}.r<l$}{
    $j_L\gets j_L+1$
  }
  \lWhile{$j_L\leq j_R$ \textbf{and} $I_{j_R}.l>r$}{
    $j_R\gets j_R-1$
  }
  \lIf{$j_L>j_R$}{
    \Return $\mathcal{U}$\label{JNP:5}\label{JNP:6}
  }
  $[L,R]\gets[\max(l,I_{j_L}.l),\min(r,I_{j_R}.r)]$\;
  \label{JNP:7}
\end{algorithm}
Algorithm~\ref{alg:CrossRangeplus} tracks the first and last ranges intersecting the current segment. During descent, their indices move inward: if no intersecting range remains, the call terminates; otherwise, $[L,R]$ is tightened for the skip-layer test. Each recursive call initializes its own indices and bounds using the unchanged range set $\mathcal{I}_q$. By terminating descent or skipping layers, these rules reduce graph inspections and the associated edge selection cost, at the expense of potentially omitting some two-hop paths.\par
\begin{figure}[!htbp]
    \centering
    \includegraphics[width=\linewidth]{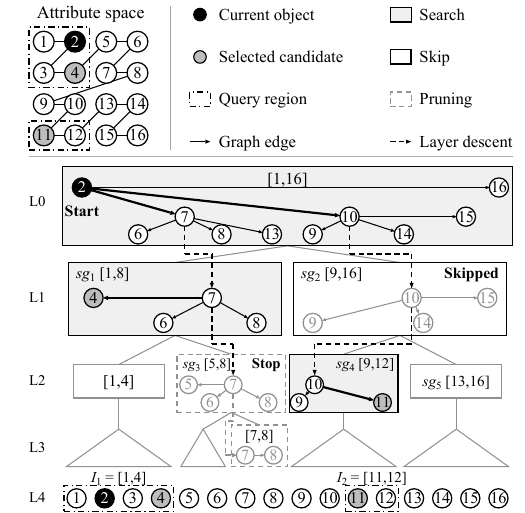}
    \Description{The search from object 2 follows edges across ranges. Object IDs give positions in the attribute ordering.}
    \caption{Cross-range edge selection from object~2 ($M=3$, $hop=2$, $count=2$). IDs denote Z-order positions.}
    \label{al}
\end{figure}

Figure~\ref{al} illustrates selection for current object~2 with $\mathcal{I}_q=\{[1,4],[11,12]\}$. The path $2\rightarrow7\rightarrow4$ discovers object~4 through the edge $7\rightarrow4$ in $sg_1$. Since $sg_3=[5,8]$ contains no qualifying objects, \textsc{Opt}~1 terminates further descent from object~7 at this segment. The edge $2\rightarrow10$ initiates exploration from object~10. Here, $sg_2$ and its child $sg_4$ have identical qualifying coverage, $[11,12]$, so \textsc{Opt}~2 skips $sg_2$. The edge $10\rightarrow11$ in $sg_4$ then discovers object~11. These paths yield the PDG edges $2\rightarrow4$ and $2\rightarrow11$.\par

\begin{figure}[!htbp]
    \centering
    \includegraphics[width=\linewidth]{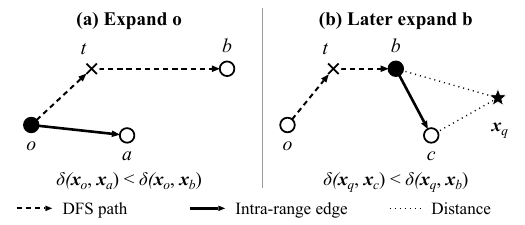}
    \Description{Solid arrows show local connections before and after expanding object b. Dashed arrows follow the recursive search through a nonqualifying object.}
    \caption{Intra-range selection: (a) a local neighbor of $o$; (b) refinement after expanding $b$. Solid arrows denote intra-range edges; dashed arrows trace DFS through non-qualifying object $t$ ($\times$). Filled circles mark the current object.}
    \label{fig:intra-range-motivation}
\end{figure}

Cross-range selection does not reserve a separate budget for local neighbors. We therefore complement it with iRangeGraph's intra-range strategy (Algorithm~\ref{alg:IntraRange}), applied to the range $I^*\in\mathcal{I}_q$ containing each expanded object's sorted position. Figure~\ref{fig:intra-range-motivation} illustrates two benefits, with $o,a$ positioned in $I_1$ and $b,c$ in $I_2$. In panel~(a), the path $o\rightarrow t\rightarrow b$ reaches another range through non-qualifying object $t$, while intra-range selection exposes a direct neighbor $a$ with $\delta(\mathbf{x}_o,\mathbf{x}_a)<\delta(\mathbf{x}_o,\mathbf{x}_b)$. In panel~(b), subsequently expanding $b$ during ANN search exposes the within-range edge $b\rightarrow c$, where $\delta(\mathbf{x}_q,\mathbf{x}_c)<\delta(\mathbf{x}_q,\mathbf{x}_b)$. This expansion is separate from the earlier two-hop DFS initiated at $o$. Intra-range selection thus provides direct local edges and supports further refinement after transitions between ranges.\par

\subsubsection{Search on the PDG}

We perform standard ANN search from a small set of sampled qualifying entry points. For each expanded object, we combine the neighbors returned by intra-range and cross-range selection, compute query-vector distances for distinct unvisited candidates, and update the candidate queue and a result set of capacity $ef$. The respective candidate budgets are $M$ and $\lceil M/2\rceil$, with $hop=2$ for cross-range selection. In this basic mode, only qualifying objects enter the candidate queue and result set. The search returns up to $k$ closest retained objects. PDG composition proceeds with the search, without materializing the complete graph beforehand.\par

\subsubsection{Analysis}

We analyze edge selection for one expanded object using the exact range set $\mathcal{I}_q$. Let $n$ be the number of objects, $t=|\mathcal{I}_q|$, and $M$ the maximum out-degree. With a candidate budget of $O(M)$, intra-range selection follows iRangeGraph and has a worst-case cost of $O(M\log n)$ per call. Its amortized cost per object over all objects in a fixed contiguous range is $O(M+\log n)$~\cite{10.1145/3698814}. For cross-range selection, let $b_1$ count the base graphs whose adjacency lists are inspected in the initial call, and $b_2$ be the maximum such count among its second-hop calls, with $b_2=0$ if none occurs. Each call follows one root-to-leaf path, so $0\leq b_1,b_2\leq\lceil\log_2 n\rceil$. Each inspected graph contributes at most $M$ neighbor examinations, and an object-level predicate check costs $T_{\varphi}$.\par

Within each call, the indices identifying the first and last intersecting ranges move monotonically inward, excluding each range at most once. Updating these indices and traversing the tree costs $O(\log n+t)$. The initial call examines at most $Mb_1$ neighbors and triggers at most $Mb_1$ second-hop calls, each examining at most $Mb_2$ neighbors. With expected constant-time insertion and membership tests for candidate sets, the total cross-range cost is $O((1+Mb_1)(\log n+t)+\allowbreak Mb_1(1+Mb_2)T_{\varphi})$. For constant-time predicate evaluation, substituting $b_1,b_2=O(\log n)$ gives the worst-case bound $O(M^2\log^2 n+Mt\log n)$. Pruning, layer skipping, and termination upon reaching the candidate budget can reduce graph inspections and recursive calls. These bounds exclude range-set derivation, entry-point selection, and query-vector distance computations.\par

\noindent\textbf{Limitations.}
The basic PDG relies on the exact range set $\mathcal{I}_q$, whose derivation and processing can be expensive. With Z-order, for example, the curve may repeatedly enter and leave a compact query region, producing many disjoint ranges. For label-sorted data, each label occupies a contiguous range, whether it represents a single categorical value or an encoded joint assignment. Selecting many labels scattered throughout the ordering can nevertheless produce numerous disjoint ranges. Processing these ranges increases segment-location and edge-selection overhead. If individual ranges also contain few objects, they can restrict intra-range navigation and increase reliance on cross-range exploration. Section~\ref{sec:pdg-optimization} addresses these issues through two complementary optimizations. Summary-guided graph selection uses attribute summaries to guide edge selection without deriving or explicitly processing the complete exact range set. Range merging reduces the number of ranges and broadens intra-range exploration by combining nearby ranges while controlling the number of included non-qualifying objects. When exact decomposition is expensive, conservative approximate covers can instead provide enlarged navigation ranges directly.\par

\section{PDG Optimization}
\label{sec:pdg-optimization}

This section addresses Challenge~3: efficiently locating relevant base graphs and selecting suitable graph scales. In the basic procedure, graph selection relies on the exact range set, whose derivation and processing can both be costly when qualifying objects occupy many disjoint ranges. This can occur even with two numeric attributes. For example, consider $n/2$ grid rows, each containing two objects at $x=0$ and $x=1$. With a Morton encoding whose least significant bit comes from $x$, Z-order alternates between the two columns. A rectangular query selecting one column therefore produces $n/2$ singleton ranges. Explicitly enumerating $t$ exact ranges requires $\Omega(t)$ time, resulting in $\Omega(n)$ enumeration overhead in the worst case before ANN search begins.\par

We address these costs through two complementary techniques. Summary-guided graph selection replaces exact-range tests with conservative predicate evaluation over segment summaries, allowing irrelevant segments and unnecessary layers to be skipped. Range merging reduces the number of navigation ranges and broadens intra-range exploration. The enlarged ranges can be obtained by merging existing exact ranges or by directly generating conservative covers; the latter also avoids exact range decomposition.\par

\subsection{Summary-Guided Graph Selection}
\label{sec:mbr-pruning}

We summarize each segment using numeric MBRs, label bitmaps, or both, according to its attribute types. Predicate evaluation over these summaries determines whether the segment can contain qualifying objects and guides the selection of its base graph.\par

\subsubsection{Attribute Summaries and Graph Selection}
\label{sec:mbr-pruning-search}

Attribute summaries are constructed bottom-up from the objects in each segment. For a segment $S$, let $\texttt{Eval}(S,\varphi_q)$ return $\mathsf{F}$ if the summaries establish that no object satisfies the predicate, $\mathsf{T}$ if they establish that every object satisfies it, and $\mathsf{U}$ otherwise. An outcome of $\mathsf{U}$ means that neither conclusion can be established from the summaries.\par

For numeric attributes, $\operatorname{MBR}(S)$ is the smallest axis-aligned hyperrectangle enclosing the objects' numeric attribute tuples. Leaf bounds come from their objects, and internal nodes combine their children's coordinate-wise minima and maxima. For a numeric box predicate defining query region $R_{\varphi}$, evaluation returns $\mathsf{F}$ if the MBR is disjoint from $R_{\varphi}$, $\mathsf{T}$ if it lies entirely within $R_{\varphi}$, and $\mathsf{U}$ otherwise. These bounds also support conservative evaluation of cross-attribute comparisons. For example, if $a^{(1)}$ and $a^{(2)}$ have bounds $[l_1,u_1]$ and $[l_2,u_2]$ within $S$, then
\[
\texttt{Eval}(S,a^{(1)}<a^{(2)})=
\begin{cases}
\mathsf{F}, & l_1\geq u_2,\\
\mathsf{T}, & u_1<l_2,\\
\mathsf{U}, & \text{otherwise}.
\end{cases}
\]
These tests use the original attribute values, independently of any normalization used for Z-order encoding.\par

For label attributes, each segment stores a single bitmap recording the labels present among its objects. When multiple label attributes are present, their value combinations are encoded as composite labels and represented in the same bitmap. Internal-node bitmaps are obtained by taking the bitwise OR of their children's bitmaps. A label condition corresponds to a set of qualifying labels under this encoding. Evaluation returns $\mathsf{F}$ if the segment's label set is disjoint from this set, $\mathsf{T}$ if it is contained in this set, and $\mathsf{U}$ otherwise.\par

For data containing both numeric and label attributes, each segment maintains a global numeric MBR and a label bitmap. When the encoded label cardinality is small, we may additionally maintain a numeric MBR for each label present in the segment. Each such MBR covers only objects carrying that label, providing tighter numeric bounds within the corresponding group. For larger label domains, we use the global MBR and label bitmap without these additional per-label summaries.\par

A query predicate may combine the numeric and label conditions described above through Boolean operators. We evaluate the complete predicate by combining these conditions' segment-level outcomes using conservative Boolean rules. AND returns $\mathsf{F}$ if any operand is $\mathsf{F}$ and $\mathsf{T}$ if all operands are $\mathsf{T}$. OR returns $\mathsf{F}$ if all operands are $\mathsf{F}$ and $\mathsf{T}$ if any operand is $\mathsf{T}$. NOT exchanges $\mathsf{T}$ and $\mathsf{F}$ while preserving $\mathsf{U}$. All remaining cases return $\mathsf{U}$.\par

The result for the complete predicate then guides graph selection. A segment can be excluded only when its summary evaluation certifies that it contains no qualifying objects. We express this condition as
\begin{equation}
\texttt{Reject}(S)
=
\bigl(\texttt{Eval}(S,\varphi_q)=\mathsf{F}\bigr).
\label{eq:reject}
\end{equation}

Using $\texttt{Reject}$ defined in Equation~\ref{eq:reject}, we apply the two traversal rules from Section~\ref{sec:pdg-search} through attribute summaries. For the current segment $S$, let $S_c$ be its child containing the current object $o$, and let $S_s$ be the sibling of $S_c$.\par

\noindent\textbf{\textsc{Opt}~1: Early termination.}
If $\texttt{Reject}(S)$ holds, neither $S$ nor its descendants contain qualifying objects. The current call returns its accumulated candidates without descending further; other DFS branches continue.\par

\noindent\textbf{\textsc{Opt}~2: Layer skipping.}
If $\texttt{Reject}(S_s)$ holds, all qualifying objects in $S$ lie in $S_c$. We skip the current layer's adjacency list and descend directly to $S_c$.\par

\begin{figure}[htbp]
    \centering
    \includegraphics[width=\linewidth]{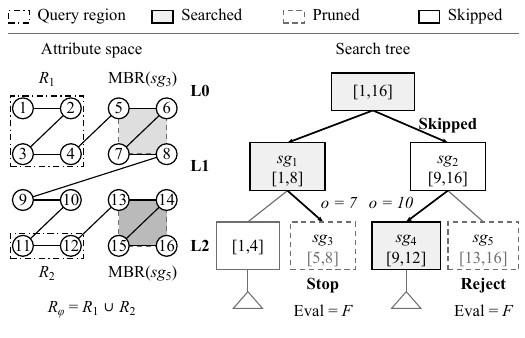}
    \Description{Bounding rectangles are compared with the query to stop the descent or skip graph layers.}
    \caption{MBR-based early termination and layer skipping.}
    \label{al2}
\end{figure}

\begin{example}
Figure~\ref{al2} illustrates the rules for numeric attributes. Since the MBR of $sg_3$ is disjoint from $R_{\varphi}$, descent from object~7 stops at $sg_3$. During exploration from object~10, sibling segment $sg_5$ is rejected for the same reason. All qualifying objects in $sg_2$ therefore lie in $sg_4$, allowing edge selection to skip $sg_2$ and descend directly to $sg_4$.
\end{example}

Algorithm~\ref{alg:CrossRange-MBR} replaces exact-range layer tests with $\texttt{Reject}$ while retaining bounded-depth DFS. The intra-range component invokes this procedure with $hop=1$ and skips visited objects before adding qualifying candidates to $\mathcal{U}$, so visited objects do not consume its candidate budget. This component allocates a separate budget to direct qualifying neighbors without restricting them to a single exact range. The cross-range component uses $hop=2$ to discover qualifying neighbors through direct edges or two-hop paths containing non-qualifying intermediate objects. For each expanded object, the candidate budgets for intra-range and cross-range edge selection are $M$ and $\lceil M/2\rceil$, respectively.\par
\begin{algorithm}
  \caption{CrossRange-Summary}
  \small
  \label{alg:CrossRange-MBR}
  \KwIn{$o$; $count$; $hop$; $\mathcal{N}$; $\varphi_q$.}
  \KwOut{$\mathcal{U}$: at most $count$ qualifying neighbor candidates.}

  \If{$hop\leq0$ \textbf{or} $count\leq0$}{
    \Return $\emptyset$\;
  }

  $\mathcal{U}\gets\emptyset$;
  $lay\gets0$;
  $S\gets$ root segment\;

  \While{$S$ is not a leaf \textbf{and} $|\mathcal{U}|<count$}{
    \If{$\texttt{Reject}(S)$}{
      \label{JRHS:5}
      \Return $\mathcal{U}$\;
      \label{JRHS:6}
    }

    $S_c\gets$ the child of $S$ containing $o$\;
    $S_s\gets$ the sibling of $S_c$\;

    \If{$\neg\texttt{Reject}(S_s)$}{
      \label{JRHS:11}
      \ForEach{$u\in\mathcal{N}_{lay,o}$}{
        \If{$\varphi_q(a_u)=\texttt{true}$}{
          $\mathcal{U}\gets\mathcal{U}\cup\{u\}$\;
        }
        \ElseIf{$hop>1$}{
          $\mathcal{U}\gets\mathcal{U}\cup
          \texttt{CrossRange-Summary}(u,count-|\mathcal{U}|,hop-1,
          \mathcal{N},\varphi_q)$\;
        }
        \If{$|\mathcal{U}|\geq count$}{
          \Return $\mathcal{U}$\;
        }
      }
    }

    $(S,lay)\gets(S_c,lay+1)$\;
  }

  \Return $\mathcal{U}$\;
\end{algorithm}

In the summary-guided implementation, entry points are sampled from conservative position covers and may therefore fail the predicate. These sampled entries may still be evaluated against the query vector, inserted into the ANN candidate queue, and expanded to initiate traversal. During DFS, objects encountered solely as non-qualifying intermediates serve only for edge discovery: their query-vector distances are not computed, and they are not inserted into the ANN queue. Only qualifying objects enter the retained result set.\par

\subsubsection{Complexity Analysis}
\label{sec:mbr-extensions-analysis}

Across $O(n)$ segments, numeric MBRs require $O(nm_{\mathrm{num}})$ scalar values, where $m_{\mathrm{num}}$ is the number of numeric attributes. Label bitmaps require $O(nC)$ bits, where $C$ is the cardinality of the encoded label domain, including composite labels when multiple label attributes are combined. Hybrid data require both summaries. Optional per-label MBRs add $O(n\bar{c}m_{\mathrm{num}})$ scalar values and $O(n\bar{c})$ label identifiers, where $\bar{c}$ is the average number of these MBRs per segment. These costs are additional to the $O(nM\log n)$ base-graph storage.\par

We analyze edge selection for one expanded object, reusing $T_{\varphi}$ from Section~\ref{sec:pdg-search} for the cost of an object-level predicate check. Let $T_{\mathrm{sum}}$ bound the cost of a segment-summary test, including bitmap processing and any per-label MBR tests for label and hybrid data. Each call descends along one root-to-leaf path and performs $O(\log n)$ summary tests, costing $O(T_{\mathrm{sum}}\log n)$, or $O(m_{\mathrm{num}}\log n)$ for numeric box predicates. If summaries identify every tested segment containing no qualifying objects, they reproduce the rejection and layer-skipping decisions of exact-range tests. However, a segment containing no qualifying objects may still have an MBR that intersects the query region. In this case, the summary cannot rule out the segment, potentially causing additional graph inspections.\par

Using $b_1$ and $b_2$ from Section~\ref{sec:pdg-search}, the initial call examines at most $Mb_1$ neighbors and initiates at most $Mb_1$ second-hop calls, each examining at most $Mb_2$ neighbors. With expected constant-time insertion and membership tests for candidate sets, the two-hop cost is $O((1+Mb_1)T_{\mathrm{sum}}\log n+\allowbreak Mb_1(1+Mb_2)T_{\varphi})$. Since $b_1,b_2=O(\log n)$, the worst-case bound is $O((MT_{\mathrm{sum}}+M^2T_{\varphi})\log^2 n)$ for two-hop selection and $O((T_{\mathrm{sum}}+MT_{\varphi})\log n)$ for one-hop selection.\par

\subsection{Range Merging}
\label{sec:range-merging}

In the range-based search of Section~\ref{sec:pdg-search}, intra-range selection is confined to the exact range containing the expanded object. When qualifying objects occupy many small ranges, this restriction can leave too few objects for local refinement. We introduce \emph{range merging} to absorb gaps between adjacent ranges and enlarge the domain of intra-range selection. Objects in the absorbed gaps may participate in navigation, while the original predicate determines admission to the retained result set. Let $\mathcal{I}_{\mathrm{merge}}$ denote the resulting navigation range set.\par

\begin{figure}[htbp]
    \centering
    \includegraphics[width=\linewidth]{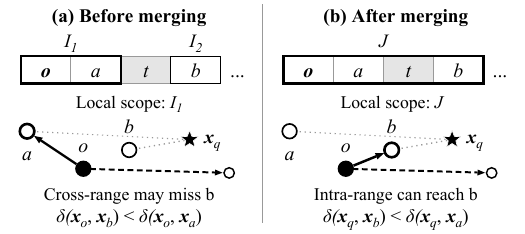}
    \Description{The comparison shows how merging nearby ranges exposes more neighbors to intra-range selection.}
    \caption{Range merging broadens intra-range navigation. Unlabeled circles represent objects in other ranges.}
    \label{fig:range-merging}
\end{figure}

Figure~\ref{fig:range-merging} illustrates this effect. Before merging, intra-range selection for $o$ is restricted to $I_1$, exposing neighbor $a$ but excluding nearby object $b$, whose position lies in $I_2$. Merging the two ranges into $J$ allows the existing edge $o\rightarrow b$ to be considered during intra-range selection.\par

To limit the additional objects included in the navigation domain, we use $\rho\geq1$ to require $\sum_{J\in\mathcal{I}_{\mathrm{merge}}}|J|\leq\rho|D_{\varphi_q}|$ for a nonempty exact range set $\mathcal{I}_q$. Here, $|J|$ counts the object positions in $J$, and $|D_{\varphi_q}|$ is obtained by summing the lengths of the exact ranges. This bound applies to the entire navigation domain and limits the total number of included non-qualifying objects to $(\rho-1)|D_{\varphi_q}|$; it does not impose the same ratio on each individual range.\par

We construct the merged ranges by preferentially absorbing smaller gaps. Starting with $I_{\min}$, a max-heap selects the largest internal gaps as separators until the total number of objects in the remaining ranges satisfies the bound. Unselected gaps are absorbed into the navigation ranges, which are then emitted in position order. If $I_{\min}$ already satisfies the bound, all internal gaps can be absorbed, and $I_{\min}$ is used directly as a single navigation range.\par

This merging procedure requires an existing exact range set. When deriving that set is expensive, an alternative is to generate enlarged navigation ranges directly by stopping Morton-prefix decomposition early. For a numeric box predicate over Z-order data, each spatial cell corresponds to a contiguous code interval. Cells disjoint from the query region are discarded, and fully contained cells contribute their entire code intervals. For a partially intersecting cell $C$, we emit its code interval and stop subdivision when $z_{\max}(C)-z_{\min}(C)+1\leq\tau$, where $z_{\min}(C)$ and $z_{\max}(C)$ are its code bounds and $\tau\geq1$ controls the stopping granularity. Otherwise, subdivision continues. The emitted code intervals are mapped to object-position ranges, and overlapping ranges are coalesced to form $\mathcal{I}_{\mathrm{merge}}$. This produces a conservative cover without first materializing the complete exact range set. Unlike $\rho$, $\tau$ controls code-space granularity and does not bound the number of included non-qualifying objects relative to qualifying objects.\par

Both constructions support ANN search over the union of $\mathcal{I}_{\mathrm{merge}}$, using the navigation range containing the current object's position for intra-range selection. For range-based cross-range selection, layer decisions use $\mathcal{I}_q$ when available and the conservative covering ranges otherwise. Cross-range edge selection returns only candidates satisfying the original predicate. Non-qualifying objects reached through intra-range navigation may have their query-vector distances computed, enter the candidate queue, and be expanded. Objects visited solely as non-qualifying cross-range DFS intermediates remain limited to edge discovery. Only qualifying objects enter the retained result set, from which the search returns up to $k$ nearest retained objects. Additional navigation objects therefore increase search work without occupying retained-result capacity.\par

When $s_{\min}$ is high, qualifying objects occupy a large fraction of $I_{\min}$, so navigation within this covering range includes relatively few non-qualifying objects. ANN search within $I_{\min}$, while retaining only qualifying objects in the result set, can therefore be efficient. By Equation~\ref{eq:local-selectivity}, $I_{\min}$ satisfies the total-size bound if and only if $s_{\min}\geq1/\rho$, allowing it to serve directly as a single navigation range.\par

\subsection{Discussion}

Both optimizations depend on the distribution of qualifying objects. Even with the same global and local selectivities, queries may induce different numbers and lengths of ranges, creating different opportunities for layer skipping and range merging. When $s_{\min}$ is low and qualifying objects are dispersed throughout $I_{\min}$, coarse segments may contain qualifying objects in both children. Neither child can then be rejected, and the sibling test cannot skip the parent layer. At the same time, absorbing enough gaps to substantially reduce the number of navigation ranges may exceed the limit imposed by $\rho$. Coarser approximate covers can reduce the number of ranges but may also admit many non-qualifying navigation objects. The gains from these optimizations may therefore be limited for predicates whose qualifying objects remain widely dispersed under the chosen ordering. Improving attribute ordering could further increase local selectivity and reduce fragmentation, strengthening graph selection and local navigation for such predicates.\par

\begin{figure*}[!htbp]
\centering
\includegraphics[width=\linewidth]{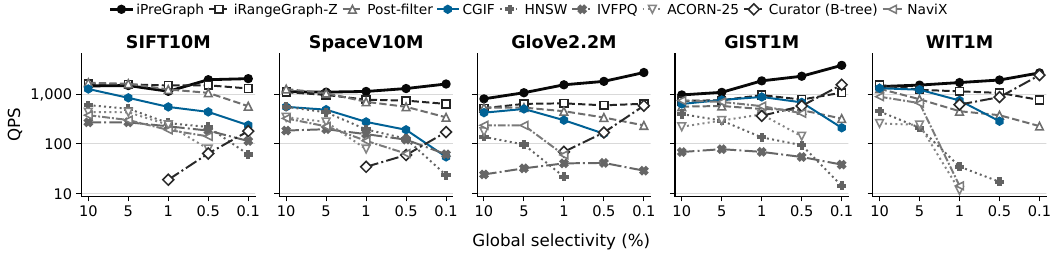}
\caption{Two-attribute numeric filtering. Selectivity decreases from left to right.}
\label{fig:exp-numeric}
\ifdefined\Description
\Description{Five log-scale panels. At 0.1 percent iPreGraph leads on all five datasets. Curator approaches its throughput on WIT.}
\fi
\end{figure*}
\section{Experiments}
\label{sec:experiments}

We ask when composing a graph for the query predicate pays for the extra work of selecting its edges. We first compare three search strategies on the same base graphs. We then vary the number and locality of the filtering attributes, examine the effect of tree fanout, and quantify the cost of constructing and storing the hierarchy.

\subsection{Experimental Setup}
\label{sec:exp-setup}

\noindent\textbf{Datasets and workloads.}
Table~\ref{tab:datasets} lists the five datasets. We use the public SIFT and GIST vectors,\footnote{\url{http://corpus-texmex.irisa.fr/}} the 10M subset of SpaceV,\footnote{\url{https://github.com/microsoft/SPTAG/tree/main/datasets/SPACEV1B}} GloVe embeddings,\footnote{\url{https://www.kaggle.com/datasets/jatinchawda/glove-corpus}} and one million images from WIT.\footnote{\url{https://github.com/google-research-datasets/wit}} Each workload contains 1,000 query vectors. We use squared Euclidean distance and compute recall@10 against the exact ten nearest qualifying objects. Global selectivity is the fraction of objects satisfying a predicate. Each workload targets one of five values: 10\%, 5\%, 1\%, 0.5\%, or 0.1\%. Thus 0.1\% corresponds to about 1,000 qualifying objects per million.

\begin{table}[!htbp]
\centering\small
\caption{Datasets and filtering attributes.}
\label{tab:datasets}
\begin{tabular*}{\linewidth}{@{}l@{\extracolsep{\fill}}rrl@{}}
\toprule
Dataset & Objects & Dim. & Attributes\\
\midrule
\textsc{SIFT10M}   & 10M & 128 & Synthetic\\
\textsc{SpaceV10M} & 10M & 100 & Synthetic\\
\textsc{GloVe2.2M} & 2.20M & 300 & Synthetic\\
\textsc{GIST1M}    & 1M & 960 & Synthetic\\
\textsc{WIT1M}     & 1M & 2,048 & Image height and width\\
\bottomrule
\end{tabular*}
\end{table}

On the first four datasets, numeric predicates constrain two integer attributes drawn from $[0,n-1]$, where $n$ is the dataset size. We also evaluate four numeric attributes on \textsc{GIST1M}. Categorical queries specify a set of allowed labels drawn from a domain of 1,000. Hybrid queries use a separate ten-label domain and combine label membership with two closed numeric intervals. On \textsc{WIT1M}, the rectangles constrain the images' recorded heights and widths. The categorical and hybrid studies therefore use the first four datasets.

\noindent\textbf{Index configurations and baselines.}
iPreGraph uses a maximum base-graph degree of $M=40$ and a construction search breadth of 1,000. Its intra-range and cross-range candidate budgets are $M$ and $\lceil M/2\rceil$, respectively, with a two-hop limit for cross-range exploration. To examine the effect of edge selection, we compare iPreGraph, Post-filter, and iRangeGraph-Z on the same Z-ordered numeric index. Post-filter searches the smallest interval covering all qualifying positions, $I_{\min}$, and checks the predicate before returning a candidate. Nonqualifying objects within this interval can still guide navigation. iRangeGraph-Z applies iRangeGraph's probabilistic multi-attribute search rule to the shared base graphs~\cite{10.1145/3698814}.

External indexes include Faiss HNSW and IVFPQ~\cite{douze2025faisslibrary}, ACORN-25 (25-64)~\cite{10.1145/3654923}, NaviX~\cite{10.14778/3749646.3749704}, Curator~\cite{10.1145/3786635}, and CGIF~\cite{10.14778/3836663.3836716}. Faiss and ACORN follow FANNBench~\cite{10.1145/3769763}. For two-attribute filtering at 0.1\% on the two 10M datasets, ACORN uses its native result selector. NaviX uses adaptive-local search. NaviX and CGIF use $M=40$ and construction breadth 1,000. CGIF combines its graph with a 4,096-list inverted file. We use a moving window of three and a replacement ratio of 0.1. We exclude workload-trained indexes such as SIEVE~\cite{10.14778/3749646.3749725}.

We evaluate Curator only at selectivities of 1\%, 0.5\%, and 0.1\%. For numeric and hybrid queries, Curator (B-tree) obtains candidate IDs through an auxiliary B-tree, checks the remaining predicate conditions, and passes the sorted qualifying IDs to its search interface. For categorical queries, we also evaluate Curator's native label index. Single-label queries directly use the label index, while label disjunctions merge posting lists online before invoking temporary-tree search.

\noindent\textbf{Experimental environment and metrics.}
Experiments run on Ubuntu 22.04 with Intel Xeon Platinum 8352Y processors and 256\,GB of RAM. Queries execute serially on one pinned CPU core, with the same search parameters applied to every query in a batch. We evaluate query efficiency using measured throughput (QPS) at Recall@10~$\geq 0.90$. Throughput figures display measured points that satisfy this recall requirement and achieve at least 10 QPS.

For iPreGraph and baselines accepting per-object predicate flags, index loading and flag preparation precede search timing. Traversal, edge selection, and query-dependent pruning are included in the measured search time. NaviX also includes the cost of finding qualifying entry objects from the flags. Curator's query time includes online filtering, generation and sorting of qualifying IDs, temporary-tree construction where required, vector search, and result materialization.

\begin{figure*}[!htbp]
\centering
\includegraphics[width=\linewidth]{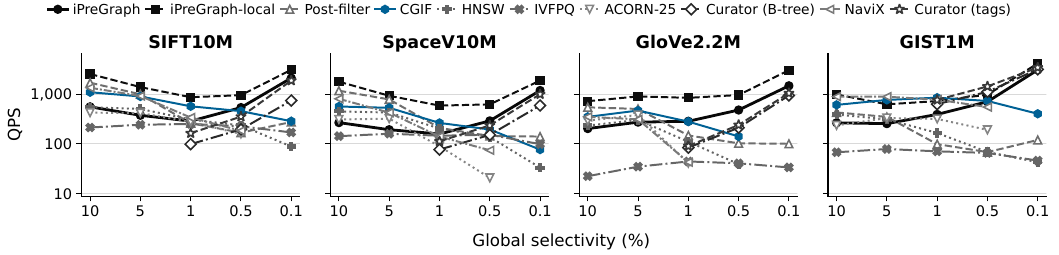}
\caption{Categorical filtering. iPreGraph-local uses span-restricted label sets, while the other series use unrestricted sets. Curator (tags) processes disjunctions online.}
\label{fig:exp-labels}
\ifdefined\Description
\Description{Four panels compare unrestricted labels with a span-restricted workload. At 0.1 percent Curator tags leads on GIST and iPreGraph leads on the other three unrestricted workloads.}
\fi
\end{figure*}
\subsection{Multi-dimensional Numeric Filtering}
\label{sec:exp1}

iPreGraph achieves the highest throughput among all evaluated external baselines across the 25 dataset--selectivity combinations (Figure~\ref{fig:exp-numeric}), with a geometric mean speedup of $2.66\times$. CGIF is the strongest external baseline in 17 of these combinations. The geometric mean speedups of iPreGraph over the fastest external baseline are $1.44\times$, $1.71\times$, $2.91\times$, $4.71\times$, and $3.98\times$ at selectivities of 10\%, 5\%, 1\%, 0.5\%, and 0.1\%, respectively. These results demonstrate the effectiveness of predicate-dedicated navigation across different dataset scales and filtering conditions.

The shared-index comparison demonstrates the value of selecting edges for the predicate. At 0.1\% selectivity, iPreGraph delivers $1.57$--$4.24\times$ the throughput of iRangeGraph-Z and $3.57$--$11.69\times$ that of Post-filter on identical base graphs. Cross-range selection connects qualifying groups, while intra-range selection supplies neighbors within them. This combination gives the search access to edges suited to the qualifying set. At both 0.5\% and 0.1\%, iPreGraph leads all evaluated strategies on every dataset. The benefit varies with the workload, as illustrated by \textsc{SIFT10M} at 1\%, where iRangeGraph-Z achieves 1,494 QPS compared with 1,137 for iPreGraph.

The advantage of iPreGraph becomes particularly pronounced under restrictive numeric predicates. On \textsc{GIST1M}, its speedup over CGIF increases from $1.52\times$ at 10\% selectivity to $17.90\times$ at 0.1\%. The results also extend to real filtering attributes. On \textsc{WIT1M}, iPreGraph achieves 2,663 QPS at 0.1\% selectivity, compared with 2,397 QPS for Curator (B-tree), while CGIF reaches a maximum recall of 62.34\% within the tested search parameters. On the two 10M datasets, ACORN-25's highest measured recalls at 0.1\% selectivity are 21.96\% and 12.48\%, respectively, illustrating the difficulty of maintaining recall under restrictive numeric predicates.

\begin{figure}[!htbp]
\centering
\includegraphics[width=0.9\linewidth]{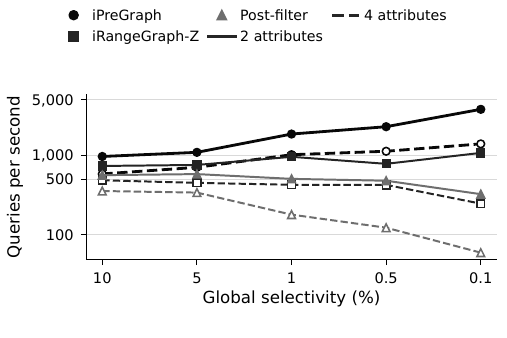}
\caption{Two- and four-attribute numeric filtering on \textsc{GIST1M}. Marker shape identifies the search strategy and line style identifies the number of attributes.}
\label{fig:exp-numeric4}
\ifdefined\Description
\Description{Three pairs of curves on GIST. Each four-attribute curve is below its two-attribute counterpart.}
\fi
\end{figure}

\noindent\textbf{Two versus four attributes.}
iPreGraph retains its advantage as filtering involves more attributes. On the four-attribute \textsc{GIST1M} workload, it outperforms both shared-index alternatives at all five selectivities, reaching $1.20$--$5.65\times$ the throughput of iRangeGraph-Z (Figure~\ref{fig:exp-numeric4}). At 0.1\%, the respective throughputs are 1,386 QPS for iPreGraph, 245 for iRangeGraph-Z, and 59 for Post-filter. CGIF achieves 219 QPS on the same workload. At 5\% and 10\% selectivity, however, the throughput difference between iPreGraph and CGIF falls below 0.4\%, indicating that their performance becomes comparable under less restrictive four-attribute predicates.

The attribute ordering helps explain this advantage. At 0.1\%, qualifying objects occupy an average of 55.38 disjoint runs in the two-attribute workload and 333.82 in the four-attribute workload, while their density within $I_{\min}$ falls from 15.87\% to 1.95\%. A single covering interval consequently includes a larger fraction of nonqualifying objects. iPreGraph uses attribute summaries to guide graph selection across these fragmented groups without enumerating every run. Although all three strategies slow down on the four-attribute workload, iPreGraph maintains the highest throughput. The comparison reflects the combined effect of attribute dimensionality, ordering, and query ranges.

The dimensionality comparison also reveals a growing advantage over the shared-index baselines. At 0.1\% selectivity, iPreGraph achieves $3.54\times$ the throughput of \mbox{iRangeGraph-Z} with two attributes and $5.65\times$ with four. Its speedup over Post-filter likewise increases from $11.69\times$ to $23.41\times$. This pattern is consistent with the greater fragmentation of qualifying positions in the four-attribute workload. The reduced density means that a covering interval contains more nonqualifying positions relative to qualifying ones. Access to graph sources at different scales allows iPreGraph to select connections for the relevant groups even when their covering interval is sparse.

\begin{figure*}[!htbp]
\centering
\includegraphics[width=\linewidth]{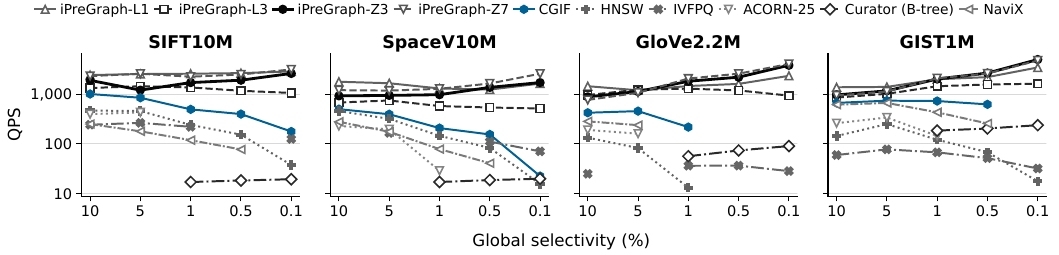}
\caption{Hybrid filtering on one label field and two numeric attributes. L and Z denote label-first and numeric-first orderings, and the suffix gives the label count. External methods use the Z3 workload.}
\label{fig:exp-hybrid}
\ifdefined\Description
\Description{Four panels for hybrid predicates. Numeric-first Z3 exceeds label-first L3 on all four datasets at each of the three lowest selectivities.}
\fi
\end{figure*}

\subsection{Categorical Label Filtering}
\label{sec:exp2}

iPreGraph can exploit label locality within a shared index (Figure~\ref{fig:exp-labels}). Restricting the query-label span to 200 increases throughput at 10\% selectivity by factors of 4.55, 6.62, 3.54, and 3.71 on \textsc{SIFT10M}, \textsc{SpaceV10M}, \textsc{GloVe2.2M}, and \textsc{GIST1M}, respectively. Concentrating the selected labels creates nearby qualifying groups that range merging can connect. These gains show how attribute ordering and graph composition respond to locality, with both query distributions using the same index.

The comparison with CGIF further illustrates the importance of label locality. With unrestricted label sets, CGIF outperforms iPreGraph in 12 of the 19 workloads where both methods reach the target recall. On \textsc{GIST1M} at 10\% selectivity, CGIF achieves 607 QPS, compared with 265 QPS for iPreGraph. Restricting the label span increases the throughput of iPreGraph to 983 QPS, while that of CGIF remains approximately 607 QPS. Across the four datasets, iPreGraph outperforms CGIF in 17 of the 19 comparable workloads with restricted label spans. These results indicate that the distribution of qualifying objects in the attribute ordering plays an important role in the effectiveness of graph composition.

With unrestricted label sets, iPreGraph benefits most at low selectivity. At 0.1\%, it leads on \textsc{SIFT10M}, \textsc{SpaceV10M}, and \textsc{GloVe2.2M}, achieving 2,097, 1,181, and 1,466 QPS, respectively. On \textsc{GIST1M}, Curator's native label index achieves 3,404 QPS compared with 3,060 for iPreGraph. At 10\%, Post-filter leads on the first three datasets and NaviX leads on \textsc{GIST1M}. Thus label selectivity and locality jointly determine the benefit of graph composition.

The label experiment also illustrates the flexibility of composing predicates at query time. On \textsc{SIFT10M} at 0.1\%, iPreGraph serves the single-label and two-label queries at 2,097 QPS. Curator achieves 1,867 QPS with online disjunction processing. Pre-indexing the 489 distinct label pairs raises Curator's throughput to 3,024 QPS at 90.02\% recall, while adding 9,737,055 object--label assignments and 2.24 seconds of construction time. This comparison exposes a trade-off between pre-indexing specific label combinations and resolving them during search. Figure~\ref{fig:exp-labels} uses Curator's online configuration.

\subsection{Hybrid Label and Numeric Filtering}
\label{sec:exp3}

Combining categorical and numeric conditions produces the largest throughput gains for iPreGraph (Figure~\ref{fig:exp-hybrid}). On the Z3 workload, iPreGraph outperforms the fastest eligible external baseline across all 20 dataset--selectivity combinations, achieving a geometric mean speedup of $4.96\times$ and a maximum speedup of $41.71\times$. CGIF is the strongest external baseline in 16 of these combinations. As selectivity decreases from 10\% to 0.1\%, the geometric mean speedup of iPreGraph increases from $1.80\times$ to $23.46\times$, demonstrating the benefit of predicate-dedicated navigation under restrictive hybrid predicates.

Mixed predicates restrict both label membership and numeric ranges. iPreGraph selects edges with respect to their combined qualifying set, drawing on base graphs at different scales to support navigation within and across relevant attribute groups. At 0.1\% selectivity, this design delivers $14.63\times$, $23.96\times$, $41.71\times$, and $20.73\times$ the throughput of the fastest eligible external baseline on \textsc{SIFT10M}, \textsc{SpaceV10M}, \textsc{GloVe2.2M}, and \textsc{GIST1M}, respectively.

Query-time composition is particularly useful when label combinations and numeric bounds vary between requests. The same base graphs serve the tested mixed predicates, while edge selection adapts navigation to the complete condition. The QPS measurements include this selection work, so the observed speedups capture the benefit after paying for graph composition. Adjacency is composed as search visits objects, concentrating this work on the explored portion of the index. Reuse across predicates and on-demand selection within each query thus work together to make predicate-specific navigation practical across the evaluated workloads.

The layout comparison further shows how attribute organization influences composition. Z3 exceeds L3 on all four datasets at 1\%, 0.5\%, and 0.1\%, with Z3/L3 throughput ratios of $2.46$--$4.06$ at 0.1\%. These ratios reflect both ordering and attribute assignment, as specified in Section~\ref{sec:exp-setup}. Wider numeric intervals can favor label-first ordering, as on \textsc{SIFT10M} at 5\%, where L3 achieves 1,436 QPS compared with 1,200 for Z3. L1 exceeds L3 in 19 of 20 dataset--selectivity combinations, while Z7 exceeds Z3 in 14. Label-set size and numeric bounds therefore shape the query workload even when global selectivity is fixed.

\subsection{Effect of Index Structure}
\label{sec:exp5}

\begin{figure}[!htbp]
\centering
\includegraphics[width=0.9\linewidth]{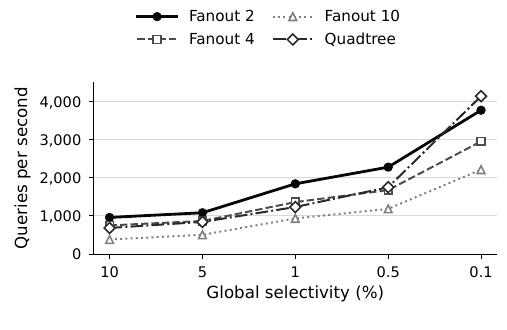}
\caption{Effect of hierarchy and partitioning on \textsc{GIST1M} with two numeric attributes. All four configurations use the same predicate batch at each selectivity.}
\label{exp5}
\ifdefined\Description
\Description{Four GIST curves. Binary branching leads among Z-ordered trees. Quadtree overtakes it at 0.1 percent.}
\fi
\end{figure}

The hierarchy experiment supports the use of multiple graph scales for edge selection (Figure~\ref{exp5}). On the same Z-ordered \textsc{GIST1M} workload, the binary tree outperforms fanouts 4 and 10 at all five selectivities, by factors of $1.25$--$1.36$ and $1.70$--$2.50$, respectively. Its finer hierarchy provides more intermediate ranges from which the query can select edges, supporting the choice of binary partitioning in iPreGraph.

A four-way Quadtree directly partitions the attribute space and uses rectangle-based pruning with top-down edge selection. The binary Z-order hierarchy leads at 10\%, 5\%, 1\%, and 0.5\% selectivity. At 0.1\%, Quadtree achieves 4,141 QPS compared with 3,774 for the binary tree, showing that direct spatial partitioning can be effective for particularly restrictive rectangles. Overall, the binary hierarchy provides the strongest performance across the tested selectivities among the Z-ordered structures.
\subsection{Index Construction and Resource Costs}
\label{sec:exp6}
\label{sec:exp-resources}

Table~\ref{tab:resources} compares index size, construction time, and peak memory usage. Disk size includes the index and required vector representations. CGIF stores vectors in both its graph and inverted file. Peak RSS covers index loading and query execution.

\begin{table}[!htbp]
\centering
\caption{Index size, construction time, and peak memory usage. Curator's two configurations share the same on-disk index.}
\label{tab:resources}
\ifdefined\Description
\Description{Resource consumption across five datasets.}
\fi
\includegraphics[width=\linewidth]{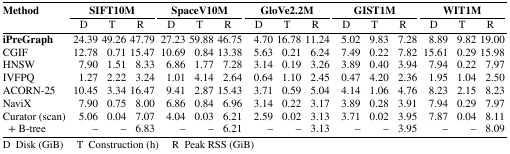}
\end{table}

iPreGraph occupies 4.70--27.23\,GiB on disk and requires 9.82--59.88 hours to construct. Its additional storage and construction costs arise from maintaining hierarchical base graphs at multiple scales and the limited construction parallelism of individual RNGs. Peak RSS ranges from 7.28 to 47.79\,GiB, partly due to temporary data duplication and attribute summary reconstruction during loading. These resource costs enable the reuse of prebuilt neighborhood information across diverse query predicates.

\section{Related Work}
\label{sec:related-work}

\noindent\textbf{Hybrid search.}
Pre-filtering evaluates predicates before vector search, whereas post-filtering removes non-qualifying objects from vector-search results. Faiss~\cite{douze2025faisslibrary} also supports ID-based filtering during search, while Milvus~\cite{10.1145/3448016.3457550} supports attribute-first and vector-first execution with cost-based plan selection. NHQ~\cite{3666122.3666814} and HQANN~\cite{10.1145/3511808.3557610} combine attribute and vector distances to guide graph construction and traversal. ACORN~\cite{10.1145/3654923} combines predicate-agnostic graph construction with predicate subgraph traversal and neighbor expansion. NaviX~\cite{10.14778/3749646.3749704} adapts HNSW exploration strategies according to the fraction of qualifying neighbors. CGIF~\cite{10.14778/3836663.3836716} combines HNSW navigation with inverted lists for predicate-aware local exploration. Curator~\cite{10.1145/3786635} targets low-selectivity filters with a shared clustering tree that contains a subtree for each indexed label. For a predicate without a prebuilt index, Curator takes the sorted IDs of qualifying vectors as input and builds a temporary subtree that it searches in the same way as a label-specific subtree. SIEVE~\cite{10.14778/3749646.3749725} uses historical query workloads to construct HNSW sub-indexes under a memory budget. Its analytical model relates index size, search time, and target recall to guide index construction and query-time strategy selection.\par

\noindent\textbf{Range-filtering ANNS.}
Range-filtering methods specialize indexing and search for numeric range constraints. SeRF~\cite{10.1145/3639324} compactly represents range-specific HNSW indexes using segment graphs. iRangeGraph~\cite{10.1145/3698814} selects edges on demand from hierarchical elemental graphs to form a range-dedicated graph. Its multi-attribute extension constructs the index on one numeric attribute and handles the remaining constraints through in-filtering, post-filtering, or probabilistic exploration of neighbors that violate those constraints. UNIFY~\cite{10.14778/3717755.3717770} supports pre-filtering, post-filtering, and hybrid filtering within a unified segmented graph index. For dynamic range-filtering ANNS, DIGRA~\cite{10.1145/3725399} combines a multi-way attribute tree with NSW graphs, while RangePQ~\cite{10.1145/3725401} integrates attribute-range indexing with product quantization. Both support object insertion and deletion.\par

\noindent\textbf{Label-filtered ANNS.}
Filtered-DiskANN~\cite{10.1145/3543507.3583552} proposes FilteredVamana, which incorporates label constraints into neighbor selection and pruning, and StitchedVamana, which merges per-label graphs and prunes the combined edges. UNG~\cite{10.1145/3698822} encodes label-set containment relationships in a Label Navigating Graph and combines them with vector proximity to support label-set equality, containment, and overlap predicates.\par

\section{Conclusion}
\label{sec:conclusion}
We presented \textbf{iPreGraph}, a composable graph indexing framework for hybrid vector search with general Boolean predicates over multiple attributes. By composing predicate-dedicated graphs on demand from hierarchical base graphs, iPreGraph enables efficient navigation within and across qualifying ranges while sharing index structures across queries. Experiments on five real-world datasets demonstrate its effectiveness across numeric, categorical, and mixed predicates, particularly under low selectivity.

\bibliographystyle{ACM-Reference-Format}
\bibliography{sample}
\end{document}